\documentclass[%
reprint,
groupedaddress,
amsmath,amssymb,
aps,
prab,
floatfix,
]{revtex4-2}

\usepackage{graphicx}
\usepackage{dcolumn}
\usepackage{bm}
\usepackage{tikz}
\usetikzlibrary {datavisualization.formats.functions}
\usetikzlibrary {arrows.meta}

\begin{document}
	
	\newcommand{\I}{\mathrm{i}}
	\newcommand{\E}{\mathrm{e}}
	\newcommand{\D}{\,\mathrm{d}}
	\newcommand{\s}{\mathrm{sign}}
	\newcommand{\sinc}{\mathrm{sinc}}
	
	\title{Fast cooling of the transverse emittance in Compton storage rings}
	
	\author{Eugene Bulyak}
	\email{bulyak@kipt.kharkov.ua; Eugene.Bulyak@desy.de}
	\affiliation{National Science Center `Kharkiv Institute of Physics and Technology', 1 Academichna str, Kharkiv, Ukraine,UA-61108}
	
	\date{\today}
	
	\begin{abstract}
		Compton sources can produce intense X- and gamma-ray beams at high photon energies in compact facilities.  We previously proposed an asymmetric fast-cooling method to mitigate the energy spread in Compton storage rings. In the present paper, we introduce a method for rapid transverse-emittance cooling of circulating electron bunches. The method employs a dispersive interaction point (IP) and a suitably displaced laser pulse, enabling selective interaction with particles at appropriate betatron phases. Our analytical results demonstrate a substantial reduction in the transverse-emittance cooling time. The feasibility of applying the proposed fast-cooling techniques to damping rings for future lepton and muon colliders is also discussed.
	\end{abstract}	 
	
	\maketitle
	\section{Introduction} 
	Storage-ring-based Compton sources employ the backscattering of laser pulses from electron bunches circulating in storage rings and can produce ultimate intensity of X- and gamma-ray photons. The main advantages of such sources are their high energy efficiency, resulting from the long beam lifetime (from tens of minutes to several hours), and the possibility of storing high-current electron beams in the sub-ampere to ampere range.
 
	 The Compton sources include both low-energy rings dedicated to X-ray production \cite{bulyak02,androsov05,bruni11,dupraz20,Jacquet24} and high-energy rings designed for gamma-ray production \cite{bulyak14b,serafini2026}. The latter are of particular interest for generating polarized gamma rays, which are an essential component of polarized positron sources for lepton colliders \cite{posipol05,kuriki08,rinolfi09}. Despite their different energy ranges and applications, these sources share a common figure of merit: maximizing the X-ray or gamma-ray yield.
	
     To maximize the emitted radiation yield, which depends on the overlap of the electron-bunch and laser-pulse densities, the interaction point (IP) is usually located in a dispersion-free section of the ring with small betatron functions. This configuration minimizes the transverse beam sizes and thereby enhances the interaction rate \cite{bulyak02,androsov05}.	

In the present paper, we propose and analytically substantiate a method for rapid transverse-emittance cooling that complements the fast cooling of the energy spread.

The paper is organized as follows. Section \ref{sec2} briefly reviews radiative cooling of the energy spread, including the asymmetric fast-cooling method developed in our earlier works. Section \ref{sec3} presents the proposed method for rapid transverse-emittance cooling. Section \ref{sec4} summarizes both fast-cooling techniques and discusses their potential applications, particularly in damping rings for future lepton colliders.

\section{Methods of radiative cooling\label{sec2}}
Each electron in a bunch circulating in a storage ring can be regarded as a three-dimensional oscillator, undergoing betatron oscillations in the two transverse degrees of freedom and synchrotron oscillations in the longitudinal phase space.

A characteristic feature of storage-ring dynamics is the strong separation of the corresponding time scales. The betatron oscillation frequency typically exceeds the synchrotron frequency by more than two orders of magnitude (see, e.g., \cite{bruni11,dupraz20,Jacquet24}). Consequently, the transverse betatron motion can be treated as a rapidly oscillating harmonic oscillator whose equilibrium point varies slowly as a result of the synchrotron motion in the longitudinal phase space.

\subsection{Radiative cooling of the energy spread}
The radiative cooling of the energy spread of a bunch circulating in a Compton storage ring can be described in terms of the synchrotron oscillation amplitude $a$:
\begin{equation}\label{eq:p}
p = \frac{\gamma-\gamma_s}{\gamma_s}=: a\sin\phi,
\end{equation}
where $\gamma$ is the Lorentz factor of a circulating electron, $\gamma_s$ is that of the synchronous electron, and $\phi$ is the synchrotron oscillation phase.

At a given phase $\phi_i$, an electron instantly loses an energy corresponding to the recoil
\[
\delta =2\gamma_s\gamma_\text{las}(1+p),
\]
where $\gamma_\text{ las}:=\hbar\omega_\text{ las}/(m_ec^2)$ is the equivalent Lorentz factor of a laser photon. As a consequence, the squared amplitude of the synchrotron oscillations changes (jumps) from $a_i$ to $a_f$ according to
\begin{equation}\label{eq:damp}
	a_f^2-a_i^2=-4a_i\gamma_s\gamma_\text{las}\sin\phi_i
-4a_i^2\gamma_s\gamma_\text{las}\sin^2\phi_i +\delta^2\; .
\end{equation}

For typical Compton storage rings, the energy acceptance is $a^{\max}\lesssim (3\text{--}5)\times10^{-2}\ll1$, while $\gamma_s\gamma_{\rm las}\lesssim10^{-3}$. 
Consequently, successive terms on the right-hand side of Eq.~\eqref{eq:damp} are progressively smaller in magnitude.

For synchrotron-like damping, the collision phase $\phi$ is assumed to be uniformly distributed over $[0,2\pi)$. Upon phase averaging, the first term vanishes (see \cite{urakawa04,bulyak10}). 

In our earlier works \cite{bulyak11b,bulyak11c,bulyak12,bulyak13a,bulyak13e}, we proposed and investigated a method of rapid radiative cooling of the energy spread of circulating electron bunches. The method relies on a finite-dispersion IP and a suitably positioned laser pulse, which selectively irradiates particles with positive energy deviations from the synchronous particle, leaving those with negative deviations unaffected.

In this configuration, the synchrotron phases $\phi_i$ of the particles undergoing Compton scattering are restricted to an interval centered at $\pi/2$:
\[
\phi_i\in[\pi/2-\Delta_\phi,\pi/2+\Delta_\phi],
\qquad \Delta_\phi\leq\pi/2.
\]
Consequently, the phase average of the first term in Eq.~\eqref{eq:damp} does not vanish and becomes dominant. To leading order in the energy-spread amplitude, this term produces an approximately amplitude-independent decrement per scattering. Thus, the resulting damping is approximately linear in the number of scatterings $n$, in contrast to the exponential damping characteristic of the symmetric configuration. 
Passing from the difference equation \eqref{eq:damp} to the differential form and retaining only the leading-order terms yields the following damping rates:
\begin{subequations}\label{eq:symasym}
\begin{align}
	-\frac{\D a}{\D n} &\approx 2a\gamma_s\gamma_\text{las}\;;
	&\qquad& \text{symmetric}, \label{eq:sym}\\
	-\frac{\D a}{\D n} &\approx 2s_\phi\gamma_s\gamma_\text{las}\;;
	&\qquad& \text{asymmetric},\label{eq:asym}
\end{align}
\end{subequations}
where $s_\phi=\langle\sin\phi\rangle \lesssim 1$ is the average of $\sin\phi$ over the interval $[\pi/2-\Delta_\phi,\pi/2+\Delta_\phi]$, for the symmetric case $s_\phi = 0$.

It should be noted that, in the asymmetric configuration described by Eq.~\eqref{eq:asym}, the symmetric damping contribution given by Eq.~\eqref{eq:sym} enters as a next-to-leading-order term.

The evolution of the energy-spread amplitude with the number of scatterings $n$ differs between the symmetric and asymmetric configurations:
\begin{align*}
a&=a_0\exp\left(-n\gamma_s\gamma_\text{las}\right)\; ; &\qquad& \text{symmetric}, \\
a&=a_0-2n\gamma_s\gamma_\text{las}\; ;&\qquad& \text{asymmetric}.
\end{align*}

According to Robinson's damping criterion \cite{wiedemann}, the transverse emittances are also damped, with decrements equal to one-half that of the energy-spread decrement.
A drawback of the asymmetric method is the simultaneous heating of the transverse emittance in the direction of dispersion, which must subsequently be damped \cite{bulyak13e}.

\section{Cooling of the transverse emittance\label{sec3}}
The essence of the asymmetric energy-spread damping described in the previous section is the selective removal of a small amount of energy from particles whose energy exceeds that of the synchronous particle. This approach cannot be directly applied to betatron oscillations because the transverse momentum component is orthogonal to the longitudinal momentum component affected by Compton scattering.

In the analysis of transverse damping, we exploit the fact that betatron oscillations are much faster than synchrotron oscillations, their frequency being higher by several orders of magnitude.

\subsection{Single-particle emittance}
Let us consider horizontal betatron oscillations coupled to the longitudinal motion at a dispersive interaction point (IP). An instantaneous change in the electron energy from $\gamma_i$ to $\gamma_f$ due to scattering off a laser photon causes the betatron pivot point to shift by
\[
d = \eta_\text{IP}(\gamma_f-\gamma_i)\; .
\]
 Here, $\eta_\text{IP}$ is the dispersion at the IP. 

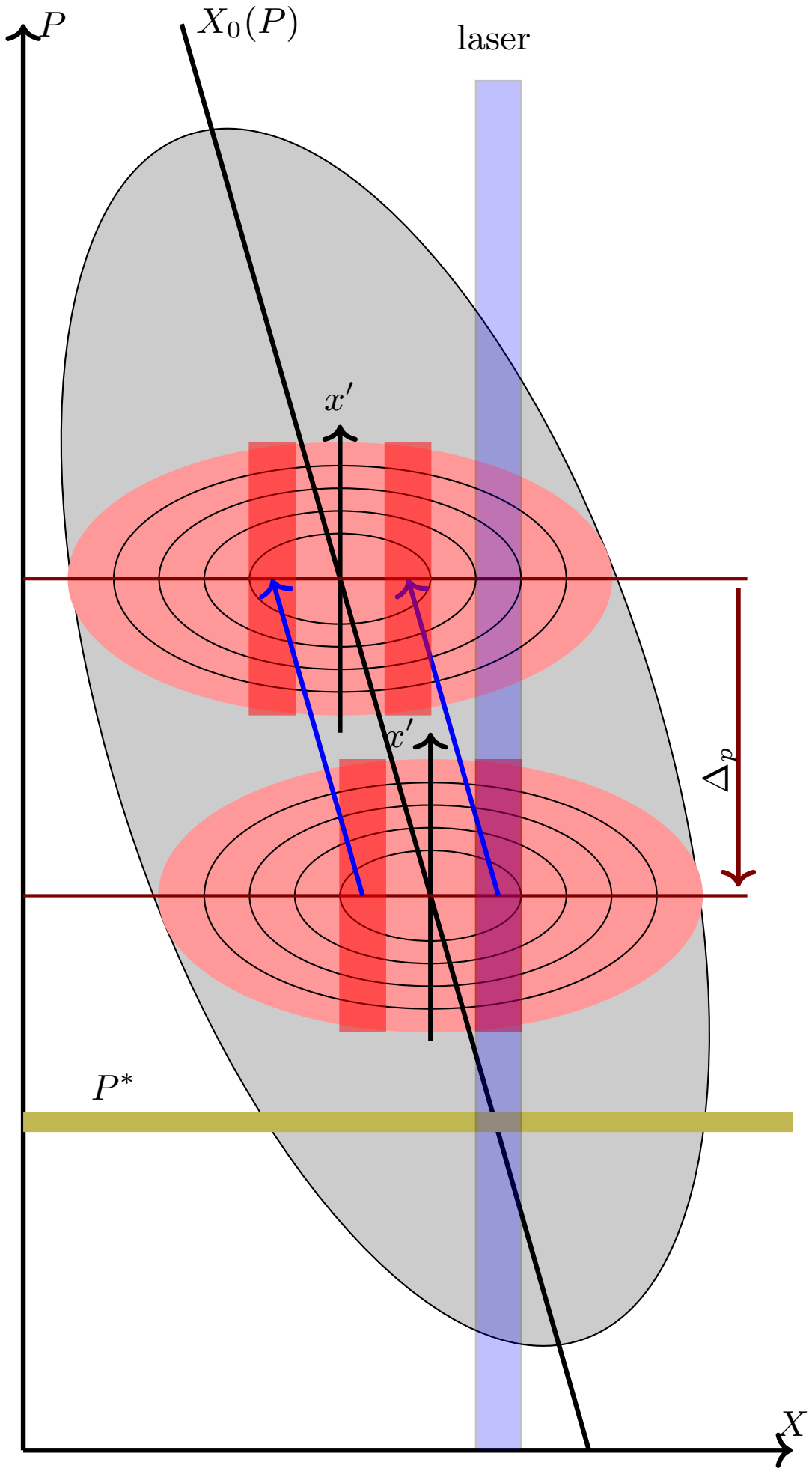
\begin{figure}
	\vspace{3mm}	
	\begin{tikzpicture} [scale=0.8]
		\filldraw[fill=gray!40] (0.5,-0.75) ellipse [x radius=7cm,y radius=3cm,rotate=108];
		
		\filldraw[color=red!40] (0,1) ellipse [x radius=3cm,y radius=1.5cm];
		\draw (0,1) ellipse [x radius=1cm,y radius=.5cm];
		\draw (0,1) ellipse [x radius=1.5cm,y radius=0.75cm];
		\draw (0,1) ellipse [x radius=2cm,y radius=1cm];
		\draw (0,1) ellipse [x radius=2.5cm,y radius=1.25cm];
		\draw [color=black,very thick,->] (0,-0.7) -- (0,2.7) node[above]{$x'$};
		
		\filldraw[color=red!40] (1,-2.5) ellipse [x radius=3cm,y radius=1.5cm];
		\draw (1,-2.5) ellipse [x radius=1cm,y radius=.5cm];
		\draw (1,-2.5) ellipse [x radius=1.5cm,y radius=0.75cm];
		\draw (1,-2.5) ellipse [x radius=2cm,y radius=1cm];
		\draw (1,-2.5) ellipse [x radius=2.5cm,y radius=1.25cm];
		\draw [color=black,very thick,->] (1,-4.1) -- (1,-0.7) node[left]{$x'$};
		
		\draw[color=black, very thick]  (2.75,-8.625) -- (-1.75,7.125) node[right,color=black]{$X_0(P)$};
		\draw [color=black,very thick,->] (-3.5,-8.625) -- (-3.5,7.125) node[right]{$P$};
		\draw [color=black,very thick,->] (-3.5,-8.625) -- (5,-8.625) node[above]{$X$};
		
		\draw [color=yellow!70!black,line width=5pt] (-3.5,-5.0)  -- (5,-5.0) ;
		\path (-2.5,-4.9) node[above]{$P^*$};
		\draw [color=red!50!black,thick](-3.5,-2.5) -- (4.5,-2.5);
		\draw [color=red!50!black,thick](-3.5,1) -- (4.5,1);
		\draw [color=red!50!black,very thick,->] (4.4,0.9) -- (4.4,-2.4); 
		\path (4.2,-0.70) node[left,rotate=90]{$\Delta_p $};
		
		\filldraw[red,semitransparent] (1.5,-4) rectangle (2,-1);
		\filldraw[red,semitransparent] (0,-4) rectangle (0.5,-1);
		\draw [color=blue,very thick,->] (1.75,-2.5) -- (0.75,1); 
		
		\filldraw[red,semitransparent] (0.5,-0.5) rectangle (1,2.5);
		\filldraw[red,semitransparent] (-1,-0.5) rectangle (-0.5,2.5);
		\draw [color=blue,very thick,->] (0.25,-2.5) -- (-.75,1); 
		
		\filldraw[fill=blue,nearly transparent] (1.5,-8.625) rectangle (2.0,6.5);
		\path  (1.7,6.7) node[above]{laser} ;
		
	\end{tikzpicture}
	\caption{Scheme. The plane of the radial coordinate $x$ versus the relative energy deviation. The line $X_0(p)$ denotes the equilibrium position (the ``pivot'') of a bunch slice with constant energy deviation $p$ at the interaction point (IP). The red trajectories illustrate the  betatron phase-space ellipses of electrons within an individual slice in the $(x,x')$ frame. The trajectory of the laser pulse is shown in blue.	\label{fig:scheme}}
\end{figure}

\begin{figure} 
	\begin{tikzpicture} [scale=1.5]
		\draw [line width=2pt, ->](-1,0) -- (3,0) node[right]{$x$};
		\draw[line width=2pt,->] (0,-4) -- (0,4) node[above]{$x'$};
		
		\draw[color=blue!50!white, line width=5pt] (1,-3.8) -- (1,3.8) node[black,above]{laser};
		
		\draw (-1,-3.5) arc [start angle=-90, end angle=90, radius=3.5cm];
		\draw (-1,-3) arc [start angle=-90, end angle=90, radius=3cm];
		\draw (-1,-2.5) arc [start angle=-90, end angle=90, radius=2.5cm];
		\filldraw[fill=black!30!white, semitransparent,draw=black] (-1,-2) arc [start angle=-90, end angle=90, radius=2cm];
		
		\draw[line width=2pt] (-1,0) -- (1,2.87);
		\draw[line width=2pt] (-1,0) -- (1,2.24);
		\draw[line width=2pt] (-1,0) -- (1,1.5);
		\draw [blue,line width=2pt] (-0.5,0) -- (1,-2.87);
		\draw [blue,line width=2pt] (-0.5,0) -- (1,-2.24);
		\draw [blue,line width=2pt] (-0.5,0) -- (1,-1.5);
		\draw [blue,line width=2pt] (-0.5,0) -- (1,0);
		
		\draw [blue] (-1,-3.2) arc [start angle=-98.9, end angle=98.9, radius=3.24cm];
		\draw [blue] (-1,-2.65) arc [start angle=-100.7, end angle=100.7, radius=2.7cm];
		\draw [blue] (-1,-2.06) arc [start angle=-103.6, end angle=103.6, radius=2.12cm];
		\filldraw[fill=blue!50!white, semitransparent,draw=blue](-1,-1.48) arc [start angle=-109.5, end angle=109.5, radius=1.5cm];
		
		\filldraw [blue!80!] (-0.5,0) circle [radius=2pt] node[above]{$X_f$};
		
		\filldraw [black] (-1,0) circle [radius=2pt] node[above]{$X_i$};;
		\filldraw [red] (1,2.87) circle [radius=2pt]  (1,-2.87) circle [radius=2pt] (1,2.24) circle [radius=2pt]  (1,-2.24) circle [radius=2pt] (1,1.5) circle [radius=2pt]  (1,-1.5) circle [radius=2pt] (1,0) circle [radius=2pt] (1.2,0) node[above,color=black]{$X_\text{las}$};
		
	\end{tikzpicture}
	\caption{Phase trajectories of oscillators in a mono-energetic slice.  The initial pivot point coordinate is $X_i$, the final one caused by interaction with a laser $X_f$. For clarity, initial amplitudes are shown  in upper half (black), final (blue) in lower half. \label{fig:pitha}}
\end{figure}
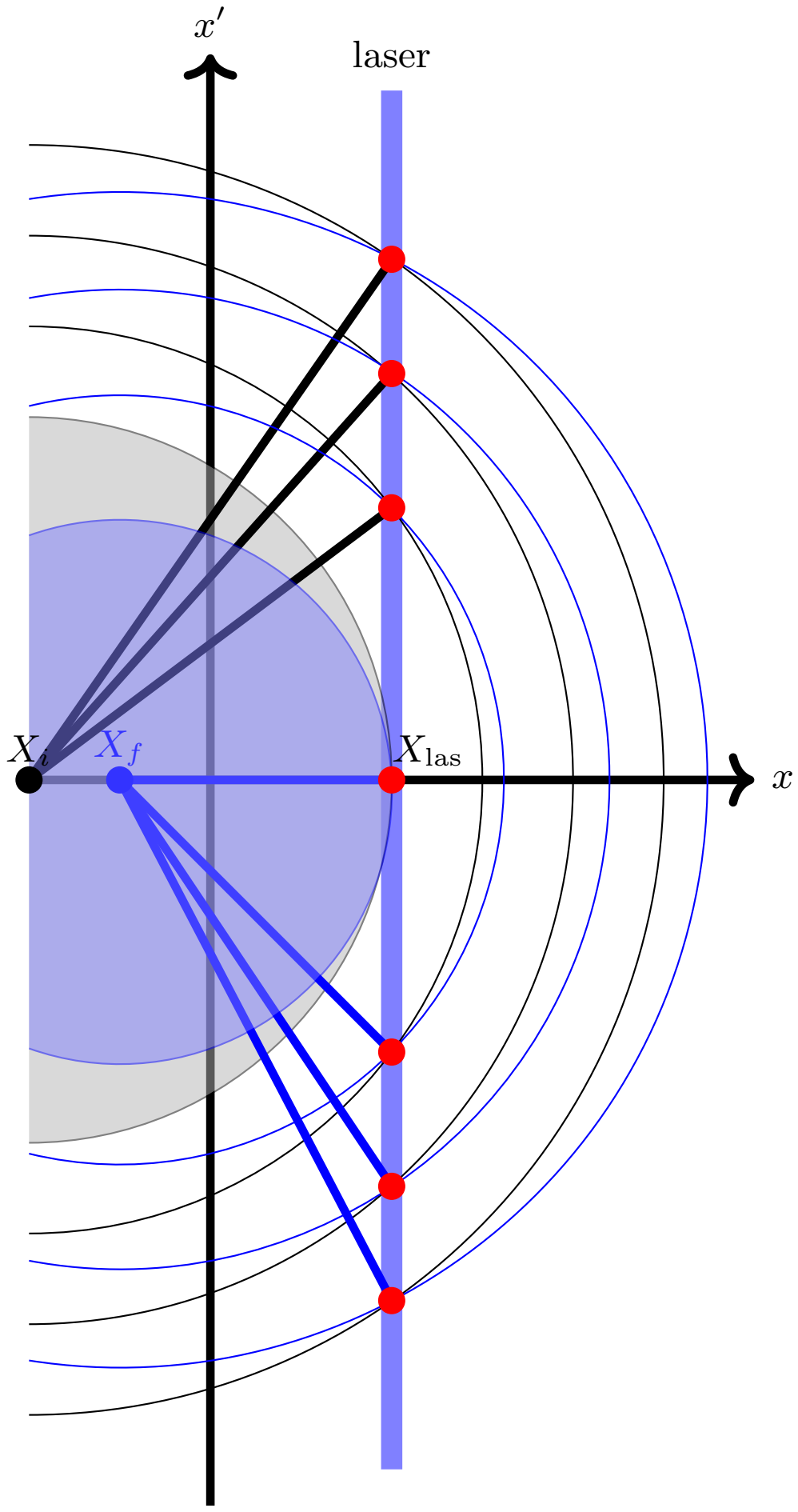

In contrast to the synchrotron oscillations where the electrons that scatter the laser photons directly loose  fraction of the longitudinal momentum, the transverse  coordinates and  velocities  remain unaffected.  At a dispersive interaction point, the lost of energy results in an abrupt shift of the oscillator pivot point $X$ as shown in Fig.~\ref{fig:pitha}:
\[
X_f  = X_i + d\; .
\] 

A geometrical approach (based on the Pythagorean theorem) yields the change in the squared oscillation amplitude, $J$, resulting from an instantaneous displacement of the pivot point from $X_i$ to $X_f=X_i+d$, while the phase-space ordinate $x'$ remains unchanged. At the instant of the displacement, the particle coordinate is fixed at $x_i=x_f=X_\text{las}$. Consequently,
\begin{align}\label{eq:pytha}
x_i& = x_f = X_\text{las}\; ; \qquad x'_i=x'_f \; ; \nonumber \\
\Rightarrow J_f &=	J_i -(X_\text{las} - X_i)^2 + [(X_\text{las}- X_i)-d]^ 2 \nonumber \\
&= J_i + d^2- 2 d (X_\text{las} - X_i)\; .
\end{align}   

Throughout this work, we use a phase-space normalization based on the Twiss beta function at the interaction point (IP), $\beta\equiv\beta_\text{ IP}$, assuming $\beta'_\text{IP}=0$. Accordingly, the normalized phase-space coordinate is defined as $x'\equiv\beta x'_\text{IP}$, and the squared oscillation amplitude is related to the single-particle emittance $\epsilon$ by $J\equiv\beta\epsilon$.

Within this approach, the instantaneous change in the squared oscillation amplitude, $J_f-J_i$, has no explicit dependence on the initial amplitude itself. Instead, it is determined by the pivot displacement $d$ and the particle's initial displacement from the laser position, $X_\text{las}-X_i$. 

Two extremes are following from Eq.~\eqref{eq:pytha}: (i) At  $X_\text{las}=X_i$ there no cooling, only heating due to the longitudinal momentum fluctuations: $J_f=J_i+d^2$, and (ii) there exists minimum cooled emittance: $J^{min} \to d=2(X_\text{las} - X_i)$. 

This behavior contrasts with the conventional synchrotron-radiation damping mechanism and the case of zero-dispersion laser cooling \cite{bulyak10}, in which the emittance decreases in proportion to its initial value. 
 
\subsection{Bunch density evolution}
Let us consider a bunch that has  the Gaussian density distributions both over the transverse coordinates $(x,x')$ with the dispersion $\sigma $ and deviation  from the synchronous energy  with the dispersion $s$:
\begin{align} \label{eq:gaussd}
F(x,x',p;\eta , \sigma, s )&:= \frac{1}{(2 \pi)^{3/2} \sigma^2 s} \\ 
&\times \exp\left[-\frac{(x-\eta p)^2+x'^2}{2\sigma^2}-\frac{p^2}{2 s^2}\right]\; .\nonumber
\end{align}

\begin{figure}
	\includegraphics[width=\columnwidth]{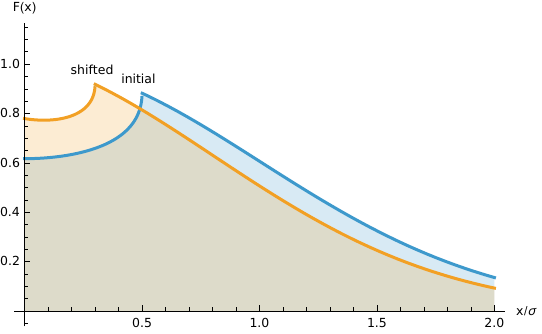} 
	\caption{Profiles of an initial (irradiated) bunch fraction and the shifted one.  Both profiles represent the red bands in Fig.~\ref{fig:scheme}  averaged over betatron oscillations.  \label{fig:inish}}
\end{figure}

An irradiated fraction of mono-energetic slice, see Fig.~\ref{fig:scheme}, after averaging over the betatron oscillation  gains  the radial probability density:  
\begin{align} \label{eq:Fpol}
	&\overline{F}(\rho ,\phi) = \frac{\rho}{\pi\sigma^2} \exp\left[-\frac{\rho^2}{2\sigma^2}\right] \Theta(\phi,2 \pi -\phi) \\ 
	&\times  \left[\Theta(\rho-x_l) \arccos \left(\frac{x_l}{\rho}\right)-\Theta(\rho-x_r)\arccos \left(\frac{x_r}{\rho}\right)\right]\; ,  \nonumber
\end{align}
where $\Theta(\cdot) $ is the Heaviside unit step function, $\rho \equiv\sqrt{J}$, $x_{l,r}$ are the coordinates of laser band edges, left and right, resp. 

The corresponding probability density in the phase-space coordinates $(x,x')$ is obtained by distributing the radial density uniformly over the phase:
\begin{align}\label{eq:Fphase}
	\overline{F}_\text{ps}(x,x')
	&=
	\frac{1}{2\pi^2\sigma^2} \exp\left[-\frac{x^2+x'^2}{2\sigma^2}\right] \\
	&\times
	\left[
	\Theta\left(\sqrt{x^2+x'^2}-x_l\right)
	\arccos\left(
	\frac{x_l}{\sqrt{x^2+x'^2}}
	\right)
	\right.
	\nonumber \\
	&\quad\left. -
	\Theta\left(\sqrt{x^2+x'^2}-x_r\right)
	\arccos\left(
	\frac{x_r}{\sqrt{x^2+x'^2}}
	\right)
	\right].\nonumber
\end{align}

\begin{figure}[tb]
	\vspace{3mm}	
	\includegraphics[width=0.8\columnwidth]{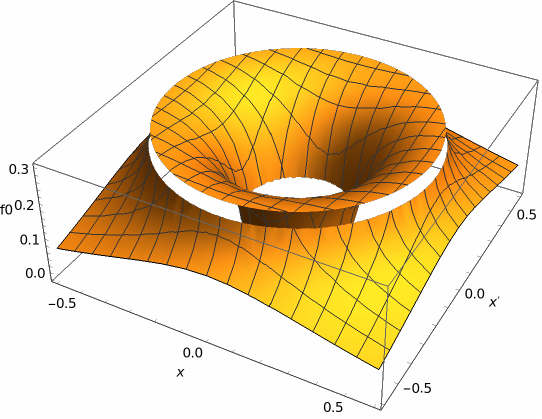} \\
	\vspace{3mm}	
	\includegraphics[width=0.8\columnwidth]{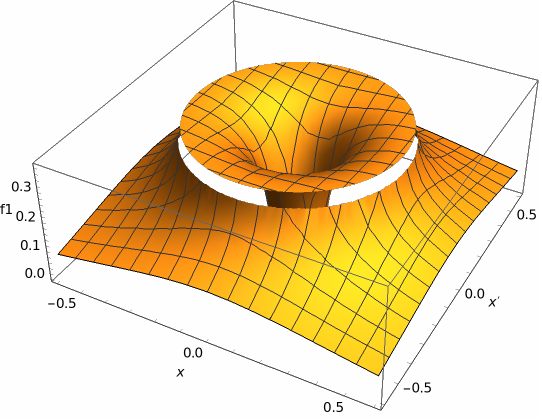} 
	\caption{Phase-space probability density functions (p.d.f.s): the highlighted region of the bunch (top), the same region after Compton-induced energy loss (bottom). 
		\label{fig:f0fi}}
\end{figure}

Probability density functions in the phase space, Eq.~\eqref{eq:Fphase}, are presented in Fig.~\ref{fig:f0fi}. From the figure, it can be seen that the p.d.f. of the irradiated fraction of the slice becomes narrower after the energy loss induced by Compton backscattering. This fraction is shifted toward the phase-space region corresponding to lower energy. 

It worth to indicate on a central hole comprising non-irradiated electrons, c.f.  gray- and blue-filled rings in Fig.~\ref{fig:pitha}. This hole shrinks while particles loosing energy.

Integration of the phase-space p.d.f. in Eq.~\eqref{eq:Fphase} over $x'$ yields the density profile of a slice subjected to $n$ consecutive shifts by $\Delta$,
\begin{equation}\label{eq:prof}
	\mathcal{F}_n(x,\Delta) = \int_R\D x' \overline{F}_{\rm ps}(x,x';x_l-n\Delta, x_r-n\Delta) \; .
\end{equation}

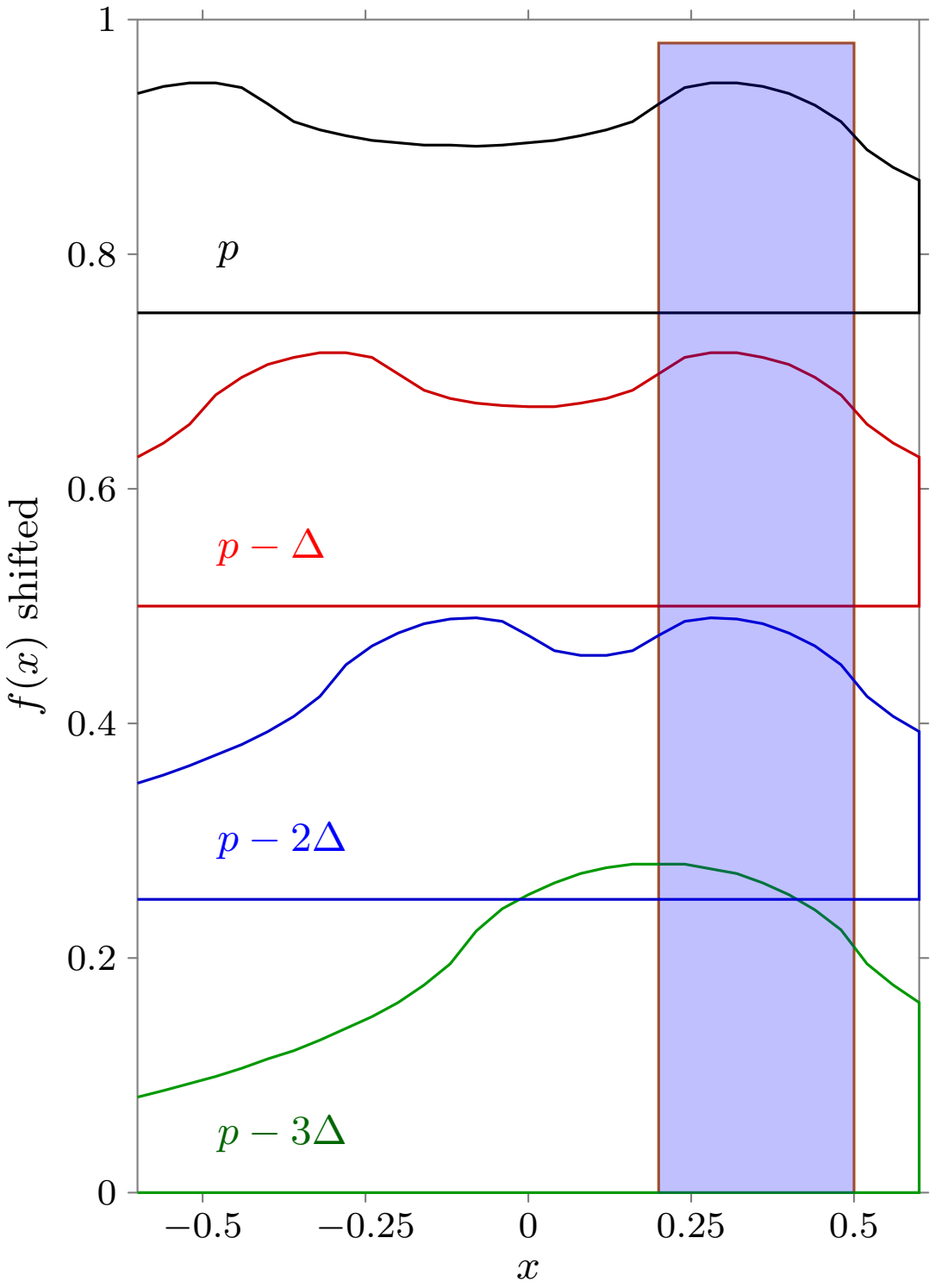
\begin{figure} 
	\begin{tikzpicture}
		\datavisualization [scientific axes, x axis = {length=6 cm,label={$x$ }}, y axis = {length=9 cm,include value=1.0,label={$f(x)$ shifted}}, visualize as line/.list={shifp,shif1,shif,ini,las},
		style sheet=strong colors]	
	data [set=las]{
		x, y
		0.2,0.0		
		0.2, 0.98
		0.5, 0.98
		0.5,0.0}		
	data [set=ini]{
		x, y
		-0.6, 0.0814
		-0.56, 0.087
		-0.52, 0.093
		-0.48, 0.099
		-0.44, 0.106
		-0.4, 0.114
		-0.36, 0.121
		-0.32, 0.130
		-0.28, 0.14
		-0.24, 0.15
		-0.2, 0.162
		-0.16, 0.177
		-0.12, 0.195
		-0.08, 0.223
		-0.04, 0.242
		0., 0.254,
		0.04, 0.264
		0.08, 0.272
		0.12, 0.277
		0.16, 0.28
		0.2, 0.28
		0.24, 0.28
		0.28, 0.276
		0.32, 0.272
		0.36, 0.264
		0.4, 0.254
		0.44, 0.241
		0.48, 0.224
		0.52, 0.195
		0.56, 0.177
		0.6, 0.162
		0.6, 0.0
		-0.6, 0.0
	}
	data [set=shif]{
		x, y
		-0.6, 0.349
		-0.56, 0.356
		-0.52, 0.364
		-0.48, 0.373
		-0.44, 0.382
		-0.4, 0.393
		-0.36, 0.406
		-0.32, 0.423
		-0.28, 0.45
		-0.24, 0.466
		-0.2, 0.477
		-0.16, 0.485
		-0.12, 0.489
		-0.08, 0.490
		-0.04, 0.487
		0., 0.475
		0.04, 0.462
		0.08, 0.458
		0.12,  0.458
		0.16, 0.462
		0.2, 0.475
		0.24, 0.487
		0.28, 0.490
		0.32, 0.489
		0.36, 0.485
		0.4,0.477
		0.44, 0.466
		0.48,  0.45
		0.52, 0.423
		0.56, 0.406
		0.6, 0.393
		0.6, 0.25
		-0.6, 0.25
	}
	data [set=shif1]{
		x, y
		-0.6,0.627
		-0.56, 0.639
		-0.52,  0.655
		-0.48, 0.680
		-0.44, 0.695
		-0.4, 0.706
		-0.36, 0.712
		-0.32, 0.716
		-0.28, 0.716
		-0.24, 0.712
		-0.2, 0.698
		-0.16, 0.684
		-0.12, 0.677
		-0.08,  0.673
		-0.04, 0.671
		0., 0.67
		0.04, 0.67
		0.08, 0.673
		0.12, 0.677
		0.16,  0.684
		0.2, 0.698
		0.24, 0.712
		0.28,  0.716
		0.32,  0.716
		0.36, 0.712
		0.4, 0.706
		0.44, 0.695
		0.48, 0.680
		0.52, 0.655
		0.56, 0.639
		0.6, 0.627
		0.6, 0.5
		-0.6, 0.5
	}
	data [set=shifp] {
		x, y
		-0.6,  0.937
		-0.56, 0.943
		-0.52, 0.946
		-0.48, 0.946
		-0.44, 0.942
		-0.4, 0.9281
		-0.36, 0.913
		-0.32, 0.906
		-0.28,  0.901
		-0.24, 0.897
		-0.2, 0.895
		-0.16, 0.893
		-0.12, 0.893
		-0.08, 0.892
		-0.04, 0.893
		0., 0.895
		0.04, 0.897
		0.08, 0.901
		0.12, 0.906
		0.16, 0.913
		0.2, 0.928
		0.24, 0.942
		0.28, 0.946
		0.32, 0.946
		0.36, 0.943
		0.4, 0.937
		0.44, 0.927
		0.48, 0.913
		0.52, 0.889
		0.56, 0.874
		0.6,  0.863
		0.6,  0.75
		-0.6,  0.75
	}
	info {
		\draw [black] (visualization cs: x=-0.5, y=0.8) 
		node[right]  {$p$} 
		(visualization cs: x=-0.5, y=0.55) node[right,red]{$p-\Delta$}
		(visualization cs: x=-0.5, y=0.3) node[right,blue]{$p-2\Delta$}
		(visualization cs: x=-0.5, y=0.05) node[right,green!40!black]{$p-3\Delta$};
		\filldraw[blue,nearly transparent] (visualization cs: x=0.2, y=0) rectangle (visualization cs: x=0.5, y=0.98) ;  
	};
\end{tikzpicture}
\caption{Density profiles of four transverse electron bunch slices with successively increasing energy deviation. The blue rectangle indicates the laser pulse.  \label{fig:conshift}}
\end{figure}

A sequence of the density profiles given by Eq.~\eqref{eq:prof} is presented in Fig.~\ref{fig:conshift}.

As can be seen from Fig.~\ref{fig:conshift}, interaction with the laser results in the formation of two peaks that are symmetric about the pivot point. The magnitude of these peaks increases successively as the amplitude of the betatron oscillations decreases. It is also worth noting that the right-hand peaks, as shown in the figure, remain within the laser ray. Thus, the laser interaction preferentially shifts the particles toward the laser-irradiated region.

Taking into account the synchrotron oscillations, schematically indicated by the blue arrows in Fig.~\ref{fig:scheme}, which return the slices to higher energy along the dispersion line $X_0(p)$, we conclude that this process results in cooling of the transverse emittance.

\begin{widetext}
	An averaged squared amplitude (proportional to emittance)over the laser-irradiated band $x=X_\text{las}$ read
	\begin{align}\label{eq:averJ}
		\langle J(d,X_\text{las} )\rangle &= \int_R \int_R \D x' \D p J_f (x,x',d) F(x,x',p;\eta , \sigma, s ) \\
		&=\frac{\sigma \left(s^4\eta^4d^2-2s^2\eta^2 \sigma^2 x d+\sigma^6+2s^4\eta^4\sigma^2+3s^2\eta^2\sigma^4+\sigma^4x^2\right)} {\left(s^2\eta^2+\sigma^2\right)^{5/2}}  \exp\left[-\frac{(d+x)^2}{2\left(s^2\eta^2+\sigma^2\right)}\right] \; .
		\nonumber
	\end{align}
\end{widetext}

As it can be seen from Eq.~\eqref{eq:averJ}, interaction with the laser may shrink (or expand) emittance depending on the dispersion at IP $\eta$, the laser shift from the synchronous orbit $x\equiv X_\text{las}$, and the energy loss due to Compton scattering $d\equiv \eta (\gamma -\gamma_s)/\gamma_s$. 
Achromatic IP, $\eta = 0, d = 0$, does not change the emittance, $J_f=J_i$.

\begin{figure}[b]
	\includegraphics[width=\columnwidth]{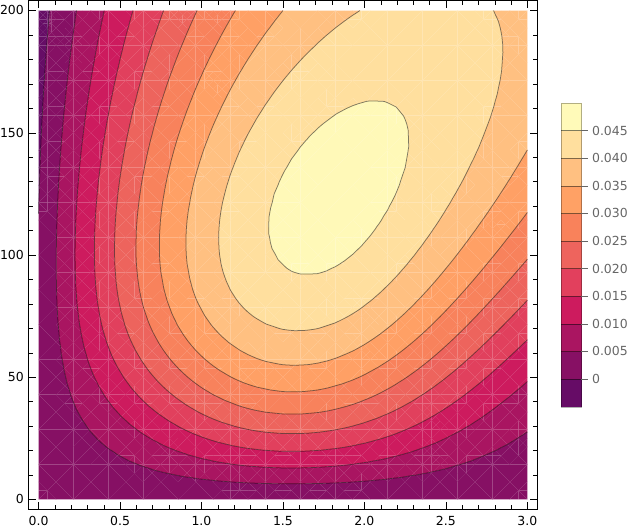} 
	\caption{$J_i-J_f$ over  the abscissa $x_\text{las}$ and ordinate $\eta$, both normalized with $\sigma_x$.  \label{fig:Thos}}
\end{figure}

As follows from Eq.~\eqref{eq:averJ} (see also Fig.~\ref{fig:Thos}), for each value of the dispersion $\eta$, there is an optimal laser-ray displacement that maximizes the damping rate.

It should be noted that the estimate in Eq.~\eqref{eq:averJ} is based on the assumption of a Gaussian transverse density distribution of the bunch. However, the laser interaction deforms the distribution of an individual slice away from its initial Gaussian form, as illustrated by Eq.~\eqref{eq:Fpol} and Fig.~\ref{fig:f0fi}. This discrepancy is mitigated by the infrequent nature of laser interactions. During the intervals between successive interactions, synchrotron-radiation fluctuations, intrabeam scattering \cite{PhysRevSTAB.4.124401}, and other processes tend to restore the approximately Gaussian density distribution.
 
Magnitude of reduction  the squared amplitude $(J_i-J_f)$ per one average recoil per circulating electron is presented in Fig.~\ref{fig:Thos} as function over the parameters $X_\text{las}$ and $\eta $, both are normalized to $\sigma_x $. The parameters ThomX  storage ring: $\sigma_x = 50\, \mu\text{m}$, $s = 0.01$, see \cite{Jacquet24}, are taken for estimations.

As it can be seen from the figure,  reduction of the squared amplitude reaches 0.045/scattering at maximum. Therefore, the radial beam size is reduced by $\approx 2$\% per scattering (rate of which is about 10\dots20 per second) at $\sigma = 50\mu\text{m}$.  It is equivalent to emittance reduction by $1\mu\text{m/scattering}$.

\section{Results and Outlook\label{sec4}}

We propose a method for rapid transverse-emittance cooling in lepton storage rings based on Compton scattering of circulating bunches by spatially and temporally localized laser pulses. The method employs a dispersive interaction point, which allows the laser to selectively interact with particles within a prescribed range of betatron phases. Successive interactions shift the oscillation pivot point toward the bunch axis, producing a damping effect substantially stronger (by a few orders of magnitude) than the 
synchrotron-radiation-like cooling.

A common feature of the symmetric (achromatic IP, see \cite{bulyak10}) and dispersive IP configurations is the spatial localization of the interaction. In the achromatic case, the emittance scales as $\epsilon_\text{achrom}\propto \beta_\text{ IP})$, whereas in the dispersive case, the emittance reduction per interaction scales as $\Delta \epsilon_\text{disp}\propto \beta_\text{IP}^{-1})$. Thus, a low-beta interaction point is advantageous in both configurations: it enhances the cooling effect.

Earlier a method of Fast Asymmetric Cooling for the Compton rings was proposed \cite{bulyak11b,bulyak11c,bulyak12,bulyak13a,bulyak13e}. The method employs dispersive collision point, which enable to expose  the laser only to the high energy half of synchrotron period. 

With inverted dispersion at the IP, or by shifting the laser pulse to the opposite side of the reference orbit, fast cooling of transverse betatron oscillations takes place simultaneously with (slow) heating of synchrotron oscillations, resulting in an increased energy spread. The increased energy spread, in turn, enhances quantum-induced particle losses and can shorten the bunch lifetime.

An interesting consequence of this mechanism is its potential role as an internal collimator. Since the innermost fraction of the bunch remains outside the laser-irradiated region, the laser interaction preferentially affects the outer part of the bunch (halo), exposing it to enhanced quantum-induced losses.

The proposed fast-cooling technique could be employed in damping rings for both linear \cite{Abramowicz2026} and circular \cite{Benedikt:2928793} lepton colliders. It could enable the design of damping rings operating at substantially lower beam energies than conventional damping rings based on synchrotron-radiation cooling with wiggler insertions.

Also fast cooling may be employed for future muon colliders \cite{delahaye2019muoncolliders,gourlay2026reportnationallabaccelerator, muoncollider}, where fast cooling of the bunches is crucial, see \cite{stratakis2025essaypathconstructionmuon,alharthy2026mucatalyst2026reportsummer}.

A promising prospect is to combine the longitudinal and transverse fast-cooling techniques to achieve strong, rapid cooling throughout the entire phase space occupied by the bunch.

\begin{acknowledgments}
	The author thanks Drs. Iryna Chaikovska and Viktor Mytrochenko of IJClab (Orsay, France) for fruitful discussions on ThomX ring beam dynamics. Computations were performed using \textsc{Wolfram Mathematica Cloud} \cite{Mathematica}. The manuscript was partially polished with the assistance of ChatGPT.
\end{acknowledgments}

\section*{Data availability}

No data or software was created or analyzed.

\providecommand{\noopsort}[1]{}\providecommand{\singleletter}[1]{#1}%


\begin{thebibliography}{27}%
	\makeatletter
	\providecommand \@ifxundefined [1]{%
		\@ifx{#1\undefined}
	}%
	\providecommand \@ifnum [1]{%
		\ifnum #1\expandafter \@firstoftwo
		\else \expandafter \@secondoftwo
		\fi
	}%
	\providecommand \@ifx [1]{%
		\ifx #1\expandafter \@firstoftwo
		\else \expandafter \@secondoftwo
		\fi
	}%
	\providecommand \natexlab [1]{#1}%
	\providecommand \enquote  [1]{``#1''}%
	\providecommand \bibnamefont  [1]{#1}%
	\providecommand \bibfnamefont [1]{#1}%
	\providecommand \citenamefont [1]{#1}%
	\providecommand \href@noop [0]{\@secondoftwo}%
	\providecommand \href [0]{\begingroup \@sanitize@url \@href}%
	\providecommand \@href[1]{\@@startlink{#1}\@@href}%
	\providecommand \@@href[1]{\endgroup#1\@@endlink}%
	\providecommand \@sanitize@url [0]{\catcode `\\12\catcode `\$12\catcode
		`\&12\catcode `\#12\catcode `\^12\catcode `\_12\catcode `\%12\relax}%
	\providecommand \@@startlink[1]{}%
	\providecommand \@@endlink[0]{}%
	\providecommand \url  [0]{\begingroup\@sanitize@url \@url }%
	\providecommand \@url [1]{\endgroup\@href {#1}{\urlprefix }}%
	\providecommand \urlprefix  [0]{URL }%
	\providecommand \Eprint [0]{\href }%
	\providecommand \doibase [0]{https://doi.org/}%
	\providecommand \selectlanguage [0]{\@gobble}%
	\providecommand \bibinfo  [0]{\@secondoftwo}%
	\providecommand \bibfield  [0]{\@secondoftwo}%
	\providecommand \translation [1]{[#1]}%
	\providecommand \BibitemOpen [0]{}%
	\providecommand \bibitemStop [0]{}%
	\providecommand \bibitemNoStop [0]{.\EOS\space}%
	\providecommand \EOS [0]{\spacefactor3000\relax}%
	\providecommand \BibitemShut  [1]{\csname bibitem#1\endcsname}%
	\let\auto@bib@innerbib\@empty
	\bibitem [{\citenamefont {Bulyak}\ \emph {et~al.}(2002)\citenamefont {Bulyak},
		\citenamefont {Gladkikh}, \citenamefont {Zelinsky}, \citenamefont
		{Karnaukhov}, \citenamefont {Kononenko}, \citenamefont {Lapshin},
		\citenamefont {Mytsykov}, \citenamefont {Telegin}, \citenamefont
		{Khodyachikh}, \citenamefont {Shcherbakov}, \citenamefont {Molodkin},
		\citenamefont {Nemoshkalenko},\ and\ \citenamefont {Shpak}}]{bulyak02}%
	\BibitemOpen
	\bibfield  {author} {\bibinfo {author} {\bibfnamefont {E.}~\bibnamefont
			{Bulyak}}, \bibinfo {author} {\bibfnamefont {P.}~\bibnamefont {Gladkikh}},
		\bibinfo {author} {\bibfnamefont {A.}~\bibnamefont {Zelinsky}}, \bibinfo
		{author} {\bibfnamefont {I.}~\bibnamefont {Karnaukhov}}, \bibinfo {author}
		{\bibfnamefont {S.}~\bibnamefont {Kononenko}}, \bibinfo {author}
		{\bibfnamefont {V.}~\bibnamefont {Lapshin}}, \bibinfo {author} {\bibfnamefont
			{A.}~\bibnamefont {Mytsykov}}, \bibinfo {author} {\bibfnamefont
			{Y.}~\bibnamefont {Telegin}}, \bibinfo {author} {\bibfnamefont
			{A.}~\bibnamefont {Khodyachikh}}, \bibinfo {author} {\bibfnamefont
			{A.}~\bibnamefont {Shcherbakov}}, \bibinfo {author} {\bibfnamefont
			{V.}~\bibnamefont {Molodkin}}, \bibinfo {author} {\bibfnamefont
			{V.}~\bibnamefont {Nemoshkalenko}},\ and\ \bibinfo {author} {\bibfnamefont
			{A.}~\bibnamefont {Shpak}},\ }\bibfield  {title} {\bibinfo {title} {Compact
			x-ray source based on {C}ompton backscattering},\ }\href@noop {} {\bibfield
		{journal} {\bibinfo  {journal} {Nucl. Instrum. Methods A}\ }\textbf {\bibinfo
			{volume} {487}},\ \bibinfo {pages} {241} (\bibinfo {year}
		{2002})}\BibitemShut {NoStop}%
	\bibitem [{\citenamefont {Androsov}\ \emph {et~al.}(2005)\citenamefont
		{Androsov}, \citenamefont {Agafonov}, \citenamefont {Botman}, \citenamefont
		{Bulyak}, \citenamefont {Drebot}, \citenamefont {Gladkikh}, \citenamefont
		{Grevtsev}, \citenamefont {Ivashchenko}, \citenamefont {Karnaukhov},
		\citenamefont {Lapshin}, \citenamefont {Lebedev}, \citenamefont {Markov},
		\citenamefont {Mocheshnikov}, \citenamefont {Mytsykov}, \citenamefont {Peev},
		\citenamefont {Ryezayev}, \citenamefont {Shcherbakov}, \citenamefont
		{Skomorokhov}, \citenamefont {Skyrda}, \citenamefont {Tatchyn}, \citenamefont
		{Telegin} \emph {et~al.}}]{androsov05}%
	\BibitemOpen
	\bibfield  {author} {\bibinfo {author} {\bibfnamefont {V.}~\bibnamefont
			{Androsov}}, \bibinfo {author} {\bibfnamefont {A.}~\bibnamefont {Agafonov}},
		\bibinfo {author} {\bibfnamefont {J.}~\bibnamefont {Botman}}, \bibinfo
		{author} {\bibfnamefont {E.}~\bibnamefont {Bulyak}}, \bibinfo {author}
		{\bibfnamefont {I.}~\bibnamefont {Drebot}}, \bibinfo {author} {\bibfnamefont
			{P.}~\bibnamefont {Gladkikh}}, \bibinfo {author} {\bibfnamefont
			{V.}~\bibnamefont {Grevtsev}}, \bibinfo {author} {\bibfnamefont
			{V.}~\bibnamefont {Ivashchenko}}, \bibinfo {author} {\bibfnamefont
			{I.}~\bibnamefont {Karnaukhov}}, \bibinfo {author} {\bibfnamefont
			{V.}~\bibnamefont {Lapshin}}, \bibinfo {author} {\bibfnamefont
			{A.}~\bibnamefont {Lebedev}}, \bibinfo {author} {\bibfnamefont
			{V.}~\bibnamefont {Markov}}, \bibinfo {author} {\bibfnamefont
			{N.}~\bibnamefont {Mocheshnikov}}, \bibinfo {author} {\bibfnamefont
			{A.}~\bibnamefont {Mytsykov}}, \bibinfo {author} {\bibfnamefont
			{F.}~\bibnamefont {Peev}}, \bibinfo {author} {\bibfnamefont {A.}~\bibnamefont
			{Ryezayev}}, \bibinfo {author} {\bibfnamefont {A.}~\bibnamefont
			{Shcherbakov}}, \bibinfo {author} {\bibfnamefont {V.}~\bibnamefont
			{Skomorokhov}}, \bibinfo {author} {\bibfnamefont {V.}~\bibnamefont {Skyrda}},
		\bibinfo {author} {\bibfnamefont {R.}~\bibnamefont {Tatchyn}}, \bibinfo
		{author} {\bibfnamefont {Y.}~\bibnamefont {Telegin}}, \emph {et~al.},\
	}\bibfield  {title} {\bibinfo {title} {X-ray generator based on {C}ompton
			scattering},\ }\href@noop {} {\bibfield  {journal} {\bibinfo  {journal}
			{Nucl. Instrum. Methods A}\ }\textbf {\bibinfo {volume} {543}},\ \bibinfo
		{pages} {58} (\bibinfo {year} {2005})}\BibitemShut {NoStop}%
	\bibitem [{\citenamefont {Bruni}\ \emph {et~al.}(2011)\citenamefont {Bruni},
		\citenamefont {Artemiev}, \citenamefont {Roux}, \citenamefont {Variola},
		\citenamefont {Zomer},\ and\ \citenamefont {Loulergue}}]{bruni11}%
	\BibitemOpen
	\bibfield  {author} {\bibinfo {author} {\bibfnamefont {C.}~\bibnamefont
			{Bruni}}, \bibinfo {author} {\bibfnamefont {N.}~\bibnamefont {Artemiev}},
		\bibinfo {author} {\bibfnamefont {R.}~\bibnamefont {Roux}}, \bibinfo {author}
		{\bibfnamefont {A.}~\bibnamefont {Variola}}, \bibinfo {author} {\bibfnamefont
			{F.}~\bibnamefont {Zomer}},\ and\ \bibinfo {author} {\bibfnamefont
			{A.}~\bibnamefont {Loulergue}},\ }\bibfield  {title} {\bibinfo {title}
		{Thomx: A high flux compact x ray source},\ }\href
	{https://doi.org/10.1051/uvx/2011007} {\bibfield  {journal} {\bibinfo
			{journal} {UVX 2010 - 10e Colloque sur les Sources Coherentes et Incoherentes
				UV, VUV et X: Applications et Developpements Recents}\ } (\bibinfo {year}
		{2011})}\BibitemShut {NoStop}%
	\bibitem [{\citenamefont {Dupraz}\ \emph {et~al.}(2020)\citenamefont {Dupraz},
		\citenamefont {Alkadi}, \citenamefont {Alves}, \citenamefont {Amoudry} \emph
		{et~al.}}]{dupraz20}%
	\BibitemOpen
	\bibfield  {author} {\bibinfo {author} {\bibfnamefont {K.}~\bibnamefont
			{Dupraz}}, \bibinfo {author} {\bibfnamefont {M.}~\bibnamefont {Alkadi}},
		\bibinfo {author} {\bibfnamefont {M.}~\bibnamefont {Alves}}, \bibinfo
		{author} {\bibfnamefont {L.}~\bibnamefont {Amoudry}}, \emph {et~al.},\
	}\bibfield  {title} {\bibinfo {title} {The {ThomX} {ICS} source},\ }\href
	{https://doi.org/https://doi.org/10.1016/j.physo.2020.100051} {\bibfield
		{journal} {\bibinfo  {journal} {Physics Open}\ }\textbf {\bibinfo {volume}
			{5}},\ \bibinfo {pages} {100051} (\bibinfo {year} {2020})}\BibitemShut
	{NoStop}%
	\bibitem [{\citenamefont {Jacquet}\ \emph {et~al.}(2024)\citenamefont
		{Jacquet}, \citenamefont {Alexandre}, \citenamefont {Alkadi}, \citenamefont
		{Alves}, \citenamefont {Amer} \emph {et~al.}}]{Jacquet24}%
	\BibitemOpen
	\bibfield  {author} {\bibinfo {author} {\bibfnamefont {M.}~\bibnamefont
			{Jacquet}}, \bibinfo {author} {\bibfnamefont {P.}~\bibnamefont {Alexandre}},
		\bibinfo {author} {\bibfnamefont {M.}~\bibnamefont {Alkadi}}, \bibinfo
		{author} {\bibfnamefont {M.}~\bibnamefont {Alves}}, \bibinfo {author}
		{\bibfnamefont {M.}~\bibnamefont {Amer}}, \emph {et~al.},\ }\bibfield
	{title} {\bibinfo {title} {First production of {X-rays} at the {ThomX}
			high-intensity {C}ompton source},\ }\href
	{https://doi.org/10.1140/epjp/s13360-024-05186-z} {\bibfield  {journal}
		{\bibinfo  {journal} {The European Physical Journal Plus}\ }\textbf {\bibinfo
			{volume} {139}},\ \bibinfo {pages} {459} (\bibinfo {year}
		{2024})}\BibitemShut {NoStop}%
	\bibitem [{\citenamefont {Bulyak}\ and\ \citenamefont
		{Urakawa}(2014)}]{bulyak14b}%
	\BibitemOpen
	\bibfield  {author} {\bibinfo {author} {\bibfnamefont {E.}~\bibnamefont
			{Bulyak}}\ and\ \bibinfo {author} {\bibfnamefont {J.}~\bibnamefont
			{Urakawa}},\ }\bibfield  {title} {\bibinfo {title} {Compton radiation for
			nuclear waste management and transmutation},\ }in\ \href@noop {} {\emph
		{\bibinfo {booktitle} {Nuclear Physics and Gamma-Ray Sources for Nuclear
				Security and Nonproliferation}}}\ (\bibinfo  {publisher} {World Scientific},\
	\bibinfo {year} {2014})\ pp.\ \bibinfo {pages} {187--194}\BibitemShut
	{NoStop}%
	\bibitem [{\citenamefont {Serafini}\ \emph {et~al.}(2026)\citenamefont
		{Serafini}, \citenamefont {Petrillo}, \citenamefont {DelDotto}, \citenamefont
		{Drebot}, \citenamefont {Giribono}, \citenamefont {Ghigo}, \citenamefont
		{Romeo}, \citenamefont {Rossi}, \citenamefont {Vaccarezza}, \citenamefont
		{Villa},\ and\ \citenamefont {Ferrario}}]{serafini2026}%
	\BibitemOpen
	\bibfield  {author} {\bibinfo {author} {\bibfnamefont {L.}~\bibnamefont
			{Serafini}}, \bibinfo {author} {\bibfnamefont {V.}~\bibnamefont {Petrillo}},
		\bibinfo {author} {\bibfnamefont {A.}~\bibnamefont {DelDotto}}, \bibinfo
		{author} {\bibfnamefont {I.}~\bibnamefont {Drebot}}, \bibinfo {author}
		{\bibfnamefont {A.}~\bibnamefont {Giribono}}, \bibinfo {author}
		{\bibfnamefont {A.}~\bibnamefont {Ghigo}}, \bibinfo {author} {\bibfnamefont
			{S.}~\bibnamefont {Romeo}}, \bibinfo {author} {\bibfnamefont {A.~R.}\
			\bibnamefont {Rossi}}, \bibinfo {author} {\bibfnamefont {C.}~\bibnamefont
			{Vaccarezza}}, \bibinfo {author} {\bibfnamefont {F.}~\bibnamefont {Villa}},\
		and\ \bibinfo {author} {\bibfnamefont {M.}~\bibnamefont {Ferrario}},\ }\href
	{https://arxiv.org/abs/2601.07897} {\bibinfo {title} {Consideration for a
			gamma source at {EupraXia}}} (\bibinfo {year} {2026}),\ \Eprint
	{https://arxiv.org/abs/2601.07897} {arXiv:2601.07897 [physics.acc-ph]}
	\BibitemShut {NoStop}%
	\bibitem [{\citenamefont {Araki}\ \emph {et~al.}(2005)\citenamefont {Araki},
		\citenamefont {Higashi}, \citenamefont {Honda}, \citenamefont {Kurihara},
		\citenamefont {Kuriki}, \citenamefont {Okugi}, \citenamefont {Omori},
		\citenamefont {Taniguchi}, \citenamefont {Terunuma}, \citenamefont {Urakawa},
		\citenamefont {Artru}, \citenamefont {Chevallier}, \citenamefont
		{Strakhovenko}, \citenamefont {Bulyak}, \citenamefont {Gladkikh},
		\citenamefont {M\"onig}, \citenamefont {Chehab}, \citenamefont {Variola},
		\citenamefont {Zommer}, \citenamefont {Guiducci}, \citenamefont {Raimondi},
		\citenamefont {Zimmermann}, \citenamefont {Sakaue}, \citenamefont {Hirose},
		\citenamefont {Washio}, \citenamefont {Sasao}, \citenamefont {Yokoyama},
		\citenamefont {Fukuda}, \citenamefont {Hirano}, \citenamefont {Takano},
		\citenamefont {Takahashi}, \citenamefont {Sato}, \citenamefont {Tsumeni},
		\citenamefont {Gao},\ and\ \citenamefont {Soskov}}]{posipol05}%
	\BibitemOpen
	\bibfield  {author} {\bibinfo {author} {\bibfnamefont {S.}~\bibnamefont
			{Araki}}, \bibinfo {author} {\bibfnamefont {Y.}~\bibnamefont {Higashi}},
		\bibinfo {author} {\bibfnamefont {Y.}~\bibnamefont {Honda}}, \bibinfo
		{author} {\bibfnamefont {Y.}~\bibnamefont {Kurihara}}, \bibinfo {author}
		{\bibfnamefont {M.}~\bibnamefont {Kuriki}}, \bibinfo {author} {\bibfnamefont
			{T.}~\bibnamefont {Okugi}}, \bibinfo {author} {\bibfnamefont
			{T.}~\bibnamefont {Omori}}, \bibinfo {author} {\bibfnamefont
			{T.}~\bibnamefont {Taniguchi}}, \bibinfo {author} {\bibfnamefont
			{N.}~\bibnamefont {Terunuma}}, \bibinfo {author} {\bibfnamefont
			{J.}~\bibnamefont {Urakawa}}, \bibinfo {author} {\bibfnamefont
			{X.}~\bibnamefont {Artru}}, \bibinfo {author} {\bibfnamefont
			{M.}~\bibnamefont {Chevallier}}, \bibinfo {author} {\bibfnamefont
			{V.}~\bibnamefont {Strakhovenko}}, \bibinfo {author} {\bibfnamefont
			{E.}~\bibnamefont {Bulyak}}, \bibinfo {author} {\bibfnamefont
			{P.}~\bibnamefont {Gladkikh}}, \bibinfo {author} {\bibfnamefont
			{K.}~\bibnamefont {M\"onig}}, \bibinfo {author} {\bibfnamefont
			{R.}~\bibnamefont {Chehab}}, \bibinfo {author} {\bibfnamefont
			{A.}~\bibnamefont {Variola}}, \bibinfo {author} {\bibfnamefont
			{F.}~\bibnamefont {Zommer}}, \bibinfo {author} {\bibfnamefont
			{S.}~\bibnamefont {Guiducci}}, \bibinfo {author} {\bibfnamefont
			{P.}~\bibnamefont {Raimondi}}, \bibinfo {author} {\bibfnamefont
			{F.}~\bibnamefont {Zimmermann}}, \bibinfo {author} {\bibfnamefont
			{K.}~\bibnamefont {Sakaue}}, \bibinfo {author} {\bibfnamefont
			{T.}~\bibnamefont {Hirose}}, \bibinfo {author} {\bibfnamefont
			{M.}~\bibnamefont {Washio}}, \bibinfo {author} {\bibfnamefont
			{N.}~\bibnamefont {Sasao}}, \bibinfo {author} {\bibfnamefont
			{H.}~\bibnamefont {Yokoyama}}, \bibinfo {author} {\bibfnamefont
			{M.}~\bibnamefont {Fukuda}}, \bibinfo {author} {\bibfnamefont
			{K.}~\bibnamefont {Hirano}}, \bibinfo {author} {\bibfnamefont
			{M.}~\bibnamefont {Takano}}, \bibinfo {author} {\bibfnamefont
			{T.}~\bibnamefont {Takahashi}}, \bibinfo {author} {\bibfnamefont
			{H.}~\bibnamefont {Sato}}, \bibinfo {author} {\bibfnamefont {A.}~\bibnamefont
			{Tsumeni}}, \bibinfo {author} {\bibfnamefont {J.}~\bibnamefont {Gao}},\ and\
		\bibinfo {author} {\bibfnamefont {V.}~\bibnamefont {Soskov}},\ }\bibfield
	{title} {\bibinfo {title} {Conceptual design of a polarised positron source
			based on {C}ompton scattering ({R}eport submitted to {S}nowmass05)},\ }in\
	\href@noop {} {\emph {\bibinfo {booktitle} {CARE/ELAN Document-2005-013,
				\url{//arXiv/physics/0509016}, CLIC Note 639, KEK Preprint 2005-60, LAL 05-94
				(2005)}}}\ (\bibinfo {year} {2005})\BibitemShut {NoStop}%
	\bibitem [{\citenamefont {Kuriki}\ \emph {et~al.}(2008)\citenamefont {Kuriki},
		\citenamefont {Araki}, \citenamefont {Higashi}, \citenamefont {Honda},
		\citenamefont {Kurihara}, \citenamefont {Okugi}, \citenamefont {Omori},
		\citenamefont {Taniguchi}, \citenamefont {Terunuma}, \citenamefont {Urakawa},
		\citenamefont {Fukuda}, \citenamefont {Hirano}, \citenamefont {Takano},
		\citenamefont {Hirose}, \citenamefont {Sakaue}, \citenamefont {Washio},
		\citenamefont {Takahashi}, \citenamefont {Shimizu}, \citenamefont {Tsunemi},
		\citenamefont {Zimmermann}, \citenamefont {Braun}, \citenamefont
		{Korostelev}, \citenamefont {Rinolfi}, \citenamefont {Schulte}, \citenamefont
		{Bulyak}, \citenamefont {Gladkikh}, \citenamefont {Moenig}, \citenamefont
		{Variola}, \citenamefont {Zomer}, \citenamefont {Artru}, \citenamefont
		{Chehab}, \citenamefont {Chevallier}, \citenamefont {Strakhovenko},
		\citenamefont {Gao}, \citenamefont {Guiducci}, \citenamefont {Raimondi},\
		and\ \citenamefont {Soskov}}]{kuriki08}%
	\BibitemOpen
	\bibfield  {author} {\bibinfo {author} {\bibfnamefont {M.}~\bibnamefont
			{Kuriki}}, \bibinfo {author} {\bibfnamefont {S.}~\bibnamefont {Araki}},
		\bibinfo {author} {\bibfnamefont {Y.}~\bibnamefont {Higashi}}, \bibinfo
		{author} {\bibfnamefont {Y.}~\bibnamefont {Honda}}, \bibinfo {author}
		{\bibfnamefont {Y.}~\bibnamefont {Kurihara}}, \bibinfo {author}
		{\bibfnamefont {T.}~\bibnamefont {Okugi}}, \bibinfo {author} {\bibfnamefont
			{T.}~\bibnamefont {Omori}}, \bibinfo {author} {\bibfnamefont
			{T.}~\bibnamefont {Taniguchi}}, \bibinfo {author} {\bibfnamefont
			{N.}~\bibnamefont {Terunuma}}, \bibinfo {author} {\bibfnamefont
			{J.}~\bibnamefont {Urakawa}}, \bibinfo {author} {\bibfnamefont
			{M.}~\bibnamefont {Fukuda}}, \bibinfo {author} {\bibfnamefont
			{K.}~\bibnamefont {Hirano}}, \bibinfo {author} {\bibfnamefont
			{M.}~\bibnamefont {Takano}}, \bibinfo {author} {\bibfnamefont
			{T.}~\bibnamefont {Hirose}}, \bibinfo {author} {\bibfnamefont
			{K.}~\bibnamefont {Sakaue}}, \bibinfo {author} {\bibfnamefont
			{M.}~\bibnamefont {Washio}}, \bibinfo {author} {\bibfnamefont
			{T.}~\bibnamefont {Takahashi}}, \bibinfo {author} {\bibfnamefont
			{H.}~\bibnamefont {Shimizu}}, \bibinfo {author} {\bibfnamefont
			{A.}~\bibnamefont {Tsunemi}}, \bibinfo {author} {\bibfnamefont
			{F.}~\bibnamefont {Zimmermann}}, \bibinfo {author} {\bibfnamefont
			{H.}~\bibnamefont {Braun}}, \bibinfo {author} {\bibfnamefont
			{M.}~\bibnamefont {Korostelev}}, \bibinfo {author} {\bibfnamefont
			{L.}~\bibnamefont {Rinolfi}}, \bibinfo {author} {\bibfnamefont
			{D.}~\bibnamefont {Schulte}}, \bibinfo {author} {\bibfnamefont
			{E.}~\bibnamefont {Bulyak}}, \bibinfo {author} {\bibfnamefont
			{P.}~\bibnamefont {Gladkikh}}, \bibinfo {author} {\bibfnamefont
			{K.}~\bibnamefont {Moenig}}, \bibinfo {author} {\bibfnamefont
			{A.}~\bibnamefont {Variola}}, \bibinfo {author} {\bibfnamefont
			{F.}~\bibnamefont {Zomer}}, \bibinfo {author} {\bibfnamefont
			{X.}~\bibnamefont {Artru}}, \bibinfo {author} {\bibfnamefont
			{R.}~\bibnamefont {Chehab}}, \bibinfo {author} {\bibfnamefont
			{M.}~\bibnamefont {Chevallier}}, \bibinfo {author} {\bibfnamefont
			{V.}~\bibnamefont {Strakhovenko}}, \bibinfo {author} {\bibfnamefont
			{J.}~\bibnamefont {Gao}}, \bibinfo {author} {\bibfnamefont {S.}~\bibnamefont
			{Guiducci}}, \bibinfo {author} {\bibfnamefont {P.}~\bibnamefont {Raimondi}},\
		and\ \bibinfo {author} {\bibfnamefont {V.}~\bibnamefont {Soskov}},\
	}\bibfield  {title} {\bibinfo {title} {{ILC} positron source based on laser
			{C}ompton},\ }\href {https://doi.org/10.1063/1.2888124} {\bibfield  {journal}
		{\bibinfo  {journal} {AIP Conference Proceedings}\ }\textbf {\bibinfo
			{volume} {980}},\ \bibinfo {pages} {92} (\bibinfo {year} {2008})},\ \Eprint
	{https://arxiv.org/abs/https://pubs.aip.org/aip/acp/article-pdf/980/1/92/11985046/92\_1\_online.pdf}
	{https://pubs.aip.org/aip/acp/article-pdf/980/1/92/11985046/92\_1\_online.pdf}
	\BibitemShut {NoStop}%
	\bibitem [{\citenamefont {Rinolfi}\ \emph {et~al.}(2009)\citenamefont
		{Rinolfi}, \citenamefont {Antoniou}, \citenamefont {Braun}, \citenamefont
		{Papaphilippou}, \citenamefont {Schulte}, \citenamefont {Vivoli},
		\citenamefont {Zimmermann}, \citenamefont {Dadoun}, \citenamefont {Lepercq},
		\citenamefont {Roux}, \citenamefont {Variola}, \citenamefont {Zomer},
		\citenamefont {Pogorelski}, \citenamefont {Yakimenko}, \citenamefont {Gai},
		\citenamefont {Liu}, \citenamefont {Kamitani}, \citenamefont {Omori},
		\citenamefont {Urakawa}, \citenamefont {Kuriki}, \citenamefont {Takahasi},
		\citenamefont {Bulyak}, \citenamefont {Gladkikh}, \citenamefont {Chehab},\
		and\ \citenamefont {Clarke}}]{rinolfi09}%
	\BibitemOpen
	\bibfield  {author} {\bibinfo {author} {\bibfnamefont {L.}~\bibnamefont
			{Rinolfi}}, \bibinfo {author} {\bibfnamefont {F.}~\bibnamefont {Antoniou}},
		\bibinfo {author} {\bibfnamefont {H.}~\bibnamefont {Braun}}, \bibinfo
		{author} {\bibfnamefont {Y.}~\bibnamefont {Papaphilippou}}, \bibinfo {author}
		{\bibfnamefont {D.}~\bibnamefont {Schulte}}, \bibinfo {author} {\bibfnamefont
			{A.}~\bibnamefont {Vivoli}}, \bibinfo {author} {\bibfnamefont
			{F.}~\bibnamefont {Zimmermann}}, \bibinfo {author} {\bibfnamefont
			{O.}~\bibnamefont {Dadoun}}, \bibinfo {author} {\bibfnamefont
			{P.}~\bibnamefont {Lepercq}}, \bibinfo {author} {\bibfnamefont
			{R.}~\bibnamefont {Roux}}, \bibinfo {author} {\bibfnamefont {A.}~\bibnamefont
			{Variola}}, \bibinfo {author} {\bibfnamefont {F.}~\bibnamefont {Zomer}},
		\bibinfo {author} {\bibfnamefont {I.}~\bibnamefont {Pogorelski}}, \bibinfo
		{author} {\bibfnamefont {V.}~\bibnamefont {Yakimenko}}, \bibinfo {author}
		{\bibfnamefont {W.}~\bibnamefont {Gai}}, \bibinfo {author} {\bibfnamefont
			{W.}~\bibnamefont {Liu}}, \bibinfo {author} {\bibfnamefont {T.}~\bibnamefont
			{Kamitani}}, \bibinfo {author} {\bibfnamefont {T.}~\bibnamefont {Omori}},
		\bibinfo {author} {\bibfnamefont {J.}~\bibnamefont {Urakawa}}, \bibinfo
		{author} {\bibfnamefont {M.}~\bibnamefont {Kuriki}}, \bibinfo {author}
		{\bibfnamefont {T.}~\bibnamefont {Takahasi}}, \bibinfo {author}
		{\bibfnamefont {E.}~\bibnamefont {Bulyak}}, \bibinfo {author} {\bibfnamefont
			{P.}~\bibnamefont {Gladkikh}}, \bibinfo {author} {\bibfnamefont
			{R.}~\bibnamefont {Chehab}},\ and\ \bibinfo {author} {\bibfnamefont
			{J.}~\bibnamefont {Clarke}},\ }\bibfield  {title} {\bibinfo {title} {The
			{CLIC} positron source based on {C}ompton schemes (report we6rfp065)},\ }in\
	\href@noop {} {\emph {\bibinfo {booktitle} {PAC'09, Vancouver, BC, Canada,
				May 2009}}}\ (\bibinfo {year} {2009})\BibitemShut {NoStop}%
	\bibitem [{\citenamefont {Urakawa}\ \emph {et~al.}(2004)\citenamefont
		{Urakawa}, \citenamefont {Kubo}, \citenamefont {Terunuma}, \citenamefont
		{Taniguchi}, \citenamefont {Yamazaki}, \citenamefont {Hirano}, \citenamefont
		{Nomura}, \citenamefont {Sakai}, \citenamefont {Takano}, \citenamefont
		{Sasao}, \citenamefont {Honda}, \citenamefont {Noda}, \citenamefont {Bulyak},
		\citenamefont {Gladkikh}, \citenamefont {Mytsykov}, \citenamefont
		{Zelinsky},\ and\ \citenamefont {Zimmermann}}]{urakawa04}%
	\BibitemOpen
	\bibfield  {author} {\bibinfo {author} {\bibfnamefont {J.}~\bibnamefont
			{Urakawa}}, \bibinfo {author} {\bibfnamefont {K.}~\bibnamefont {Kubo}},
		\bibinfo {author} {\bibfnamefont {N.}~\bibnamefont {Terunuma}}, \bibinfo
		{author} {\bibfnamefont {T.}~\bibnamefont {Taniguchi}}, \bibinfo {author}
		{\bibfnamefont {Y.}~\bibnamefont {Yamazaki}}, \bibinfo {author}
		{\bibfnamefont {K.}~\bibnamefont {Hirano}}, \bibinfo {author} {\bibfnamefont
			{M.}~\bibnamefont {Nomura}}, \bibinfo {author} {\bibfnamefont
			{I.}~\bibnamefont {Sakai}}, \bibinfo {author} {\bibfnamefont
			{M.}~\bibnamefont {Takano}}, \bibinfo {author} {\bibfnamefont
			{N.}~\bibnamefont {Sasao}}, \bibinfo {author} {\bibfnamefont
			{Y.}~\bibnamefont {Honda}}, \bibinfo {author} {\bibfnamefont
			{A.}~\bibnamefont {Noda}}, \bibinfo {author} {\bibfnamefont {E.}~\bibnamefont
			{Bulyak}}, \bibinfo {author} {\bibfnamefont {P.}~\bibnamefont {Gladkikh}},
		\bibinfo {author} {\bibfnamefont {A.}~\bibnamefont {Mytsykov}}, \bibinfo
		{author} {\bibfnamefont {A.}~\bibnamefont {Zelinsky}},\ and\ \bibinfo
		{author} {\bibfnamefont {F.}~\bibnamefont {Zimmermann}},\ }\bibfield  {title}
	{\bibinfo {title} {Electron beam cooling by laser},\ }\href@noop {}
	{\bibfield  {journal} {\bibinfo  {journal} {Nucl. Instrum. Methods A}\
		}\textbf {\bibinfo {volume} {532}},\ \bibinfo {pages} {388} (\bibinfo {year}
		{2004})}\BibitemShut {NoStop}%
	\bibitem [{\citenamefont {Bulyak}\ \emph {et~al.}(2010)\citenamefont {Bulyak},
		\citenamefont {Gladkikh}, \citenamefont {Rinolfi}, \citenamefont {Omori},\
		and\ \citenamefont {Urakawa}}]{bulyak10}%
	\BibitemOpen
	\bibfield  {author} {\bibinfo {author} {\bibfnamefont {E.}~\bibnamefont
			{Bulyak}}, \bibinfo {author} {\bibfnamefont {P.}~\bibnamefont {Gladkikh}},
		\bibinfo {author} {\bibfnamefont {L.}~\bibnamefont {Rinolfi}}, \bibinfo
		{author} {\bibfnamefont {T.}~\bibnamefont {Omori}},\ and\ \bibinfo {author}
		{\bibfnamefont {J.}~\bibnamefont {Urakawa}},\ }\bibfield  {title} {\bibinfo
		{title} {Beam dynamics in {C}ompton rings with laser cooling (report
			tupd093)},\ }in\ \href@noop {} {\emph {\bibinfo {booktitle} {IPAC 2010,
				Kyoto, Japan, 23-28 May 2010}}}\ (\bibinfo {year} {2010})\BibitemShut
	{NoStop}%
	\bibitem [{\citenamefont {Bulyak}\ \emph
		{et~al.}(2011{\natexlab{a}})\citenamefont {Bulyak}, \citenamefont {Urakawa},\
		and\ \citenamefont {Zimmermann}}]{bulyak11b}%
	\BibitemOpen
	\bibfield  {author} {\bibinfo {author} {\bibfnamefont {E.}~\bibnamefont
			{Bulyak}}, \bibinfo {author} {\bibfnamefont {J.}~\bibnamefont {Urakawa}},\
		and\ \bibinfo {author} {\bibfnamefont {F.}~\bibnamefont {Zimmermann}},\
	}\bibfield  {title} {\bibinfo {title} {Asymmetric laser radiant cooling in
			storage rings (report mop064)},\ }in\ \href@noop {} {\emph {\bibinfo
			{booktitle} {PAC 2011, New York, U.S.A., March 28 -- April 1, 2011
				\url{http://www.bnl.gov/pac11/}}}}\ (\bibinfo {year} {2011})\BibitemShut
	{NoStop}%
	\bibitem [{\citenamefont {Bulyak}\ \emph
		{et~al.}(2011{\natexlab{b}})\citenamefont {Bulyak}, \citenamefont {Urakawa},\
		and\ \citenamefont {Zimmermann}}]{bulyak11c}%
	\BibitemOpen
	\bibfield  {author} {\bibinfo {author} {\bibfnamefont {E.}~\bibnamefont
			{Bulyak}}, \bibinfo {author} {\bibfnamefont {J.}~\bibnamefont {Urakawa}},\
		and\ \bibinfo {author} {\bibfnamefont {F.}~\bibnamefont {Zimmermann}},\
	}\bibfield  {title} {\bibinfo {title} {Fast cooling of bunches in {C}ompton
			storage rings},\ }in\ \href@noop {} {\emph {\bibinfo {booktitle} {IPAC 2011,
				San Sebastian, Spain, Sept, 2011 \url{http://www.jacow.org/}, rep.
				WEPZ011}}}\ (\bibinfo {year} {2011})\BibitemShut {NoStop}%
	\bibitem [{\citenamefont {Bulyak}\ \emph {et~al.}(2012)\citenamefont {Bulyak},
		\citenamefont {Urakawa},\ and\ \citenamefont {Zimmermann}}]{bulyak12}%
	\BibitemOpen
	\bibfield  {author} {\bibinfo {author} {\bibfnamefont {E.}~\bibnamefont
			{Bulyak}}, \bibinfo {author} {\bibfnamefont {J.}~\bibnamefont {Urakawa}},\
		and\ \bibinfo {author} {\bibfnamefont {F.}~\bibnamefont {Zimmermann}},\
	}\bibfield  {title} {\bibinfo {title} {Further study on fast cooling in
			{C}ompton storage rings (report moppp004)},\ }in\ \href@noop {} {\emph
		{\bibinfo {booktitle} {IPAC 2012, New Orleans, U.S.A., 21-25 May 2012}}}\
	(\bibinfo {year} {2012})\BibitemShut {NoStop}%
	\bibitem [{\citenamefont {Bulyak}\ \emph
		{et~al.}(2013{\natexlab{a}})\citenamefont {Bulyak}, \citenamefont {Urakawa},\
		and\ \citenamefont {Zimmermann}}]{bulyak13a}%
	\BibitemOpen
	\bibfield  {author} {\bibinfo {author} {\bibfnamefont {E.}~\bibnamefont
			{Bulyak}}, \bibinfo {author} {\bibfnamefont {J.}~\bibnamefont {Urakawa}},\
		and\ \bibinfo {author} {\bibfnamefont {F.}~\bibnamefont {Zimmermann}},\
	}\bibfield  {title} {\bibinfo {title} {Effect of transverse coupling on
			asymmetric cooling in {C}ompton rings (rep tupwa050)},\ }in\ \href@noop {}
	{\emph {\bibinfo {booktitle} {IPAC 2013, Shanghai, China, 13-17 May 2013}}}\
	(\bibinfo {year} {2013})\BibitemShut {NoStop}%
	\bibitem [{\citenamefont {Bulyak}\ \emph
		{et~al.}(2013{\natexlab{b}})\citenamefont {Bulyak}, \citenamefont {Urakawa},\
		and\ \citenamefont {Zimmermann}}]{bulyak13e}%
	\BibitemOpen
	\bibfield  {author} {\bibinfo {author} {\bibfnamefont {E.}~\bibnamefont
			{Bulyak}}, \bibinfo {author} {\bibfnamefont {J.}~\bibnamefont {Urakawa}},\
		and\ \bibinfo {author} {\bibfnamefont {F.}~\bibnamefont {Zimmermann}},\
	}\bibfield  {title} {\bibinfo {title} {Compton ring with laser radiative
			cooling},\ }in\ \href@noop {} {\emph {\bibinfo {booktitle} {Polarized
				Positron 2011-Proceedings of the 6th Annual Workshop. Edited by Gai Wei.
				Published by World Scientific Publishing Co. Pte. Ltd., ISBN\#
				9789814401043}}}\ (\bibinfo {year} {2013})\ pp.\ \bibinfo {pages}
	{137--143}\BibitemShut {NoStop}%
	\bibitem [{\citenamefont {Wiedemann}(2015)}]{wiedemann}%
	\BibitemOpen
	\bibfield  {author} {\bibinfo {author} {\bibfnamefont {H.}~\bibnamefont
			{Wiedemann}},\ }\href
	{https://doi.org/https://doi.org/10.1007/978-3-319-18317-6} {\emph {\bibinfo
			{title} {Particle Accelerator Physics, 4th ed.}}}\ (\bibinfo  {publisher}
	{Springer Cham},\ \bibinfo {year} {2015})\BibitemShut {NoStop}%
	\bibitem [{\citenamefont {Kubo}\ and\ \citenamefont
		{Oide}(2001)}]{PhysRevSTAB.4.124401}%
	\BibitemOpen
	\bibfield  {author} {\bibinfo {author} {\bibfnamefont {K.}~\bibnamefont
			{Kubo}}\ and\ \bibinfo {author} {\bibfnamefont {K.}~\bibnamefont {Oide}},\
	}\bibfield  {title} {\bibinfo {title} {Intrabeam scattering in electron
			storage rings},\ }\href {https://doi.org/10.1103/PhysRevSTAB.4.124401}
	{\bibfield  {journal} {\bibinfo  {journal} {Phys. Rev. ST Accel. Beams}\
		}\textbf {\bibinfo {volume} {4}},\ \bibinfo {pages} {124401} (\bibinfo {year}
		{2001})}\BibitemShut {NoStop}%
	\bibitem [{\citenamefont {Abramowicz}\ \emph {et~al.}(2026)\citenamefont
		{Abramowicz}, \citenamefont {Adli}, \citenamefont {Alharthi}, \citenamefont
		{Almanza-Soto} \emph {et~al.}}]{Abramowicz2026}%
	\BibitemOpen
	\bibfield  {author} {\bibinfo {author} {\bibfnamefont {H.}~\bibnamefont
			{Abramowicz}}, \bibinfo {author} {\bibfnamefont {E.}~\bibnamefont {Adli}},
		\bibinfo {author} {\bibfnamefont {F.}~\bibnamefont {Alharthi}}, \bibinfo
		{author} {\bibfnamefont {M.}~\bibnamefont {Almanza-Soto}}, \emph {et~al.},\
	}\bibfield  {title} {\bibinfo {title} {A linear collider vision for the
			future of particle physics},\ }\href
	{https://doi.org/10.1140/epjs/s11734-026-02153-w} {\bibfield  {journal}
		{\bibinfo  {journal} {Eur. Phys. J. Spec. Top}\ }\textbf {\bibinfo {volume}
			{235}},\ \bibinfo {pages} {1641} (\bibinfo {year} {2026})}\BibitemShut
	{NoStop}%
	\bibitem [{\citenamefont {Benedikt}\ \emph {et~al.}(2025)\citenamefont
		{Benedikt}, \citenamefont {Bartmann}, \citenamefont {Burnet}, \citenamefont
		{Carli}, \citenamefont {Chance}, \citenamefont {Craievich}, \citenamefont
		{Giovannozzi}, \citenamefont {Grojean}, \citenamefont {Gutleber},
		\citenamefont {Hanke}, \citenamefont {Henriques}, \citenamefont {Janot},
		\citenamefont {Lourenco}, \citenamefont {Mangano}, \citenamefont {Otto},
		\citenamefont {Poole}, \citenamefont {Rajagopalan}, \citenamefont
		{Raubenheimer}, \citenamefont {Todesco}, \citenamefont {Ulrici},
		\citenamefont {Watson}, \citenamefont {Wilkinson}, \citenamefont
		{Zimmermann},\ and\ \citenamefont {Auchmann}}]{Benedikt:2928793}%
	\BibitemOpen
	\bibfield  {author} {\bibinfo {author} {\bibfnamefont {M.}~\bibnamefont
			{Benedikt}}, \bibinfo {author} {\bibfnamefont {W.}~\bibnamefont {Bartmann}},
		\bibinfo {author} {\bibfnamefont {J.-P.}\ \bibnamefont {Burnet}}, \bibinfo
		{author} {\bibfnamefont {C.}~\bibnamefont {Carli}}, \bibinfo {author}
		{\bibfnamefont {A.}~\bibnamefont {Chance}}, \bibinfo {author} {\bibfnamefont
			{P.}~\bibnamefont {Craievich}}, \bibinfo {author} {\bibfnamefont
			{M.}~\bibnamefont {Giovannozzi}}, \bibinfo {author} {\bibfnamefont
			{C.}~\bibnamefont {Grojean}}, \bibinfo {author} {\bibfnamefont
			{J.}~\bibnamefont {Gutleber}}, \bibinfo {author} {\bibfnamefont
			{K.}~\bibnamefont {Hanke}}, \bibinfo {author} {\bibfnamefont
			{A.}~\bibnamefont {Henriques}}, \bibinfo {author} {\bibfnamefont
			{P.}~\bibnamefont {Janot}}, \bibinfo {author} {\bibfnamefont
			{C.}~\bibnamefont {Lourenco}}, \bibinfo {author} {\bibfnamefont
			{M.}~\bibnamefont {Mangano}}, \bibinfo {author} {\bibfnamefont
			{T.}~\bibnamefont {Otto}}, \bibinfo {author} {\bibfnamefont {J.~H.}\
			\bibnamefont {Poole}}, \bibinfo {author} {\bibfnamefont {S.}~\bibnamefont
			{Rajagopalan}}, \bibinfo {author} {\bibfnamefont {T.}~\bibnamefont
			{Raubenheimer}}, \bibinfo {author} {\bibfnamefont {E.}~\bibnamefont
			{Todesco}}, \bibinfo {author} {\bibfnamefont {L.}~\bibnamefont {Ulrici}},
		\bibinfo {author} {\bibfnamefont {T.~P.}\ \bibnamefont {Watson}}, \bibinfo
		{author} {\bibfnamefont {G.}~\bibnamefont {Wilkinson}}, \bibinfo {author}
		{\bibfnamefont {F.}~\bibnamefont {Zimmermann}},\ and\ \bibinfo {author}
		{\bibfnamefont {B.}~\bibnamefont {Auchmann}},\ }\href
	{https://doi.org/10.17181/CERN.EBAY.7W4X} {\emph {\bibinfo {title} {{Future
					Circular Collider Feasibility Study Report Volume 2: Accelerators, technical
					infrastructure and safety}}}},\ \bibinfo {type} {Tech. Rep.}\ (\bibinfo
	{institution} {CERN},\ \bibinfo {address} {Geneva},\ \bibinfo {year}
	{2025})\BibitemShut {NoStop}%
	\bibitem [{\citenamefont {Delahaye}\ \emph {et~al.}(2019)\citenamefont
		{Delahaye}, \citenamefont {Diemoz}, \citenamefont {Long}, \citenamefont
		{Mansoulié}, \citenamefont {Pastrone}, \citenamefont {Rivkin}, \citenamefont
		{Schulte}, \citenamefont {Skrinsky},\ and\ \citenamefont
		{Wulzer}}]{delahaye2019muoncolliders}%
	\BibitemOpen
	\bibfield  {author} {\bibinfo {author} {\bibfnamefont {J.~P.}\ \bibnamefont
			{Delahaye}}, \bibinfo {author} {\bibfnamefont {M.}~\bibnamefont {Diemoz}},
		\bibinfo {author} {\bibfnamefont {K.}~\bibnamefont {Long}}, \bibinfo {author}
		{\bibfnamefont {B.}~\bibnamefont {Mansoulié}}, \bibinfo {author}
		{\bibfnamefont {N.}~\bibnamefont {Pastrone}}, \bibinfo {author}
		{\bibfnamefont {L.}~\bibnamefont {Rivkin}}, \bibinfo {author} {\bibfnamefont
			{D.}~\bibnamefont {Schulte}}, \bibinfo {author} {\bibfnamefont
			{A.}~\bibnamefont {Skrinsky}},\ and\ \bibinfo {author} {\bibfnamefont
			{A.}~\bibnamefont {Wulzer}},\ }\href {https://arxiv.org/abs/1901.06150}
	{\bibinfo {title} {Muon colliders}} (\bibinfo {year} {2019}),\ \Eprint
	{https://arxiv.org/abs/1901.06150} {arXiv:1901.06150 [physics.acc-ph]}
	\BibitemShut {NoStop}%
	\bibitem [{\citenamefont {Gourlay}\ \emph {et~al.}(2026)\citenamefont
		{Gourlay}, \citenamefont {Mitchell}, \citenamefont {Nanni}, \citenamefont
		{Peggs}, \citenamefont {Pilat}, \citenamefont {Piot}, \citenamefont
		{Rimmer},\ and\ \citenamefont
		{Russell}}]{gourlay2026reportnationallabaccelerator}%
	\BibitemOpen
	\bibfield  {author} {\bibinfo {author} {\bibfnamefont {S.}~\bibnamefont
			{Gourlay}}, \bibinfo {author} {\bibfnamefont {C.}~\bibnamefont {Mitchell}},
		\bibinfo {author} {\bibfnamefont {E.}~\bibnamefont {Nanni}}, \bibinfo
		{author} {\bibfnamefont {S.}~\bibnamefont {Peggs}}, \bibinfo {author}
		{\bibfnamefont {F.}~\bibnamefont {Pilat}}, \bibinfo {author} {\bibfnamefont
			{P.}~\bibnamefont {Piot}}, \bibinfo {author} {\bibfnamefont {R.}~\bibnamefont
			{Rimmer}},\ and\ \bibinfo {author} {\bibfnamefont {S.}~\bibnamefont
			{Russell}},\ }\href {https://arxiv.org/abs/2611.06680} {\bibinfo {title}
		{Report of the national lab accelerator study group for a muon collider}}
	(\bibinfo {year} {2026}),\ \Eprint {https://arxiv.org/abs/2611.06680}
	{arXiv:2611.06680 [physics.acc-ph]} \BibitemShut {NoStop}%
	\bibitem [{\citenamefont {Palmer}\ \emph {et~al.}(2026)\citenamefont {Palmer},
		\citenamefont {Schulte},\ and\ \citenamefont {Shiltsev}}]{muoncollider}%
	\BibitemOpen
	\bibfield  {author} {\bibinfo {author} {\bibfnamefont {M.~A.}\ \bibnamefont
			{Palmer}}, \bibinfo {author} {\bibfnamefont {D.}~\bibnamefont {Schulte}},\
		and\ \bibinfo {author} {\bibfnamefont {V.}~\bibnamefont {Shiltsev}},\ }\href
	{https://arxiv.org/abs/2611.22982} {\bibinfo {title} {Muon collider:
			{Towards} the energy frontier}} (\bibinfo {year} {2026}),\ \Eprint
	{https://arxiv.org/abs/2611.22982} {arXiv:2611.22982 [physics.acc-ph]}
	\BibitemShut {NoStop}%
	\bibitem [{\citenamefont
		{Stratakis}(2025)}]{stratakis2025essaypathconstructionmuon}%
	\BibitemOpen
	\bibfield  {author} {\bibinfo {author} {\bibfnamefont {D.}~\bibnamefont
			{Stratakis}},\ }\href {https://arxiv.org/abs/2504.10295} {\bibinfo {title}
		{Essay: A path for the construction of a muon collider}} (\bibinfo {year}
	{2025}),\ \Eprint {https://arxiv.org/abs/2504.10295} {arXiv:2504.10295
		[hep-ex]} \BibitemShut {NoStop}%
	\bibitem [{\citenamefont {Alharthy}\ \emph {et~al.}(2026)\citenamefont
		{Alharthy}, \citenamefont {Beckwith}, \citenamefont {Chan}, \citenamefont
		{Clark}, \citenamefont {Hanna}, \citenamefont {Isaac}, \citenamefont
		{Morton}, \citenamefont {Rao}, \citenamefont {Riggall}, \citenamefont
		{Robertson}, \citenamefont {Dasu}, \citenamefont {Lee}, \citenamefont
		{Apresyan}, \citenamefont {Bidault}, \citenamefont {Brooks}, \citenamefont
		{Dasu}, \citenamefont {Dhar}, \citenamefont {Gessner}, \citenamefont
		{Hedges}, \citenamefont {Lee}, \citenamefont {Luo}, \citenamefont {Morozov},
		\citenamefont {Nanni}, \citenamefont {Neuffer}, \citenamefont {Orimoto},
		\citenamefont {Snively}, \citenamefont {Tully},\ and\ \citenamefont
		{Yonehara}}]{alharthy2026mucatalyst2026reportsummer}%
	\BibitemOpen
	\bibfield  {author} {\bibinfo {author} {\bibfnamefont {R.}~\bibnamefont
			{Alharthy}}, \bibinfo {author} {\bibfnamefont {R.}~\bibnamefont {Beckwith}},
		\bibinfo {author} {\bibfnamefont {S.~H.~P.}\ \bibnamefont {Chan}}, \bibinfo
		{author} {\bibfnamefont {O.}~\bibnamefont {Clark}}, \bibinfo {author}
		{\bibfnamefont {C.}~\bibnamefont {Hanna}}, \bibinfo {author} {\bibfnamefont
			{H.}~\bibnamefont {Isaac}}, \bibinfo {author} {\bibfnamefont
			{S.}~\bibnamefont {Morton}}, \bibinfo {author} {\bibfnamefont
			{P.}~\bibnamefont {Rao}}, \bibinfo {author} {\bibfnamefont {C.}~\bibnamefont
			{Riggall}}, \bibinfo {author} {\bibfnamefont {P.}~\bibnamefont {Robertson}},
		\bibinfo {author} {\bibfnamefont {S.}~\bibnamefont {Dasu}}, \bibinfo {author}
		{\bibfnamefont {L.}~\bibnamefont {Lee}}, \bibinfo {author} {\bibfnamefont
			{A.}~\bibnamefont {Apresyan}}, \bibinfo {author} {\bibfnamefont
			{N.}~\bibnamefont {Bidault}}, \bibinfo {author} {\bibfnamefont
			{S.}~\bibnamefont {Brooks}}, \bibinfo {author} {\bibfnamefont
			{S.}~\bibnamefont {Dasu}}, \bibinfo {author} {\bibfnamefont {A.}~\bibnamefont
			{Dhar}}, \bibinfo {author} {\bibfnamefont {S.}~\bibnamefont {Gessner}},
		\bibinfo {author} {\bibfnamefont {M.}~\bibnamefont {Hedges}}, \bibinfo
		{author} {\bibfnamefont {L.}~\bibnamefont {Lee}}, \bibinfo {author}
		{\bibfnamefont {T.}~\bibnamefont {Luo}}, \bibinfo {author} {\bibfnamefont
			{V.}~\bibnamefont {Morozov}}, \bibinfo {author} {\bibfnamefont
			{E.}~\bibnamefont {Nanni}}, \bibinfo {author} {\bibfnamefont
			{D.}~\bibnamefont {Neuffer}}, \bibinfo {author} {\bibfnamefont
			{T.}~\bibnamefont {Orimoto}}, \bibinfo {author} {\bibfnamefont
			{E.}~\bibnamefont {Snively}}, \bibinfo {author} {\bibfnamefont
			{C.}~\bibnamefont {Tully}},\ and\ \bibinfo {author} {\bibfnamefont
			{K.}~\bibnamefont {Yonehara}},\ }\href {https://arxiv.org/abs/2612.08521}
	{\bibinfo {title} {$\mu${CATALYST} 2026 report: Summer accelerator physics
			traineeship for muon collider challenges}} (\bibinfo {year} {2026}),\ \Eprint
	{https://arxiv.org/abs/2612.08521} {arXiv:2612.08521 [physics.acc-ph]}
	\BibitemShut {NoStop}%
	\bibitem [{\citenamefont {{Wolfram Research{,} Inc.}}(2026)}]{Mathematica}%
	\BibitemOpen
	\bibfield  {author} {\bibinfo {author} {\bibnamefont {{Wolfram Research{,}
					Inc.}}},\ }\href@noop {} {\bibinfo {title} {Mathematica, {V}ersion 15.0}}
	(\bibinfo {year} {2026}),\ \bibinfo {note} {{C}hampaign, IL,
		2026}\BibitemShut {NoStop}%
\end{thebibliography}
\end{document}